\documentclass[aps,prb,two column, superscriptaddress,amsmath,amssymb]{revtex4-2}

\usepackage{graphicx}
\usepackage{epsfig}
\usepackage{epstopdf}
\usepackage{amsmath}
\usepackage{amssymb}
\usepackage{amsthm}
\usepackage{amsfonts}
\usepackage{braket}
\usepackage{xcolor}
\usepackage[normalem]{ulem}
\usepackage{mhchem}
\usepackage{textcomp,mathcomp}
\usepackage{accents}

\graphicspath{{Images/}}

\begin{document}

\title{Detection of Competing Antiferromagnetic Interlayer Coupling in Bulk Ferromagnetic CrSiTe$_3$ via ESR}

\setcounter{footnote}{1}
\author{Shibnath Mandal}
\thanks{These authors contributed equally to this work.}

\affiliation{School of Physical Sciences, Indian Association for the Cultivation of Science, 2A \& B
Raja S. C. Mullick Road, Jadavpur, Kolkata - 700032, India}

\author{Oleksii Laguta}
\thanks{These authors contributed equally to this work.}
\affiliation{Central European Institute of Technology, Brno University of Technology, Purky\v nova 656/123, 61200
Brno, Czech Republic}

\author{Soumik Das}
\affiliation{School of Physical Sciences, Indian Association for the Cultivation of Science, 2A \& B
Raja S. C. Mullick Road, Jadavpur, Kolkata - 700032, India}
\author{Ulkar Jabbarli}
\affiliation{Faculty of Physics, Institute of Theoretical Physics, University of Warsaw, Pasteura 5, 02093, Warsaw, Poland}
\author{Zdeněk Sofer}
\affiliation{Dept. of Inorganic Chemistry, University of Chemistry and Technology Prague, Technicka 5, 166 28 Prague 6, Czech Republic}

\author{Magdalena Birowska}
\affiliation{Faculty of Physics, Institute of Theoretical Physics, University of Warsaw, Pasteura 5, 02093, Warsaw, Poland}

\author{Petr Neugebauer}
\affiliation{Central European Institute of Technology, Brno University of Technology, Purky\v nova 656/123, 61200
Brno, Czech Republic}

\author{Subhadeep Datta}
\email{sspsdd@iacs.res.in}

\affiliation{School of Physical Sciences, Indian Association for the Cultivation of Science, 2A \& B
Raja S. C. Mullick Road, Jadavpur, Kolkata - 700032, India}

\begin{abstract}
\textbf{
Low-energy interlayer exchange coupling plays a crucial role in stabilizing long-range magnetic order in two-dimensional (2D) van der Waals magnets. Among this class of materials, bulk ferromagnetic CrSiTe$_3$ is particularly notable for its crossover from 2D short-range spin correlations to three-dimensional (3D) long-range magnetic order driven by weak interlayer interactions, although the nature of this coupling remains elusive. Here, we employ high-resolution electron spin resonance (ESR) spectroscopy up to 300 GHz to investigate the spin dynamics across the magnetic transition. 
Temperature-dependent ESR measurements reveal the emergence of an additional resonance mode at approximately $\sim 50$ K, above the bulk Curie temperature, appearing at $\sim 3.65~\mathrm{T}$ at 100 GHz alongside the primary ferromagnetic resonance (FMR) mode at $\sim 3.18~\mathrm{T}$. Frequency-dependent analysis within a coupled-layer resonance model associates this branch with an out-of-phase collective response characterized by an effective antiferromagnetic interlayer exchange field. DFT+U calculations reveal a microscopic interlayer exchange network containing competing FM and AFM contributions, 
with the balance shifting toward a stronger AFM component as the temperature decreases. These results establish ESR as a sensitive probe of competing interlayer spin dynamics in CrSiTe$_3$.}

\end{abstract}

\maketitle

\section{introduction}
In low-dimensional magnetic systems, the hierarchy among dominant exchange interactions ($J \sim 1$--$10$ meV), weak interunit coupling ($J' \sim 10^{-2}$--$10^{-1}$ meV), and magnetic anisotropy energy ($K \sim \mu$eV--meV) governs the emergence of collective order, dimensional crossover, and low-energy excitation spectra.
In this context, the coupling between ferromagnetic (FM) layers mediated by weak antiferromagnetic (AFM) exchange interactions is of fundamental interest in both engineered and naturally occurring magnetic systems, as it provides a generic route to stabilize layered magnetic order with tunable interlayer alignment, enabling control over spin transport, and field-driven phase transitions in device scale \cite{lopez2022dynamic,peng2020magnetic,hu2020van,bae2022exciton}.
In artificial heterostructures, such coupling is commonly realized through the RKKY interaction across nonmagnetic spacer layers, forming the basis of synthetic antiferromagnets \cite{Grunberg1986,parkin1990oscillations,parkin1991oscillatory}.
An analogous magnetic configuration occurs naturally in some
layered magnetic materials, where FM order within the layers coexists with AFM interlayer coupling, resulting in an A-type antiferromagnetic state. In such materials, the sign and magnitude of the effective exchange interactions are determined by the interplay between orbital hybridization, local bonding geometry, electronic
correlations, and the available exchange pathways.
This competition is particularly relevant in Cr$^{3+}$-based layered
magnets, where the Cr$^{3+}$ ions have a $t_{2g}^{3}e_g^{0}$ electronic
configuration. In edge-sharing Cr--ligand octahedra, the near-$90^\circ$
bonding geometry can favor FM intralayer superexchange, whereas
the substantially weaker interlayer exchange may involve several competing
paths with different signs and magnitudes \cite{zhang2019unveiling,klein2022control}. Consequently, small
changes in electronic correlations or lattice geometry can modify the
balance between FM and AFM interlayer exchange
contributions.

Layered Cr-based magnets exhibit a broad range of interlayer magnetic configurations. In compounds such as CrCl$_3$, CrPS$_4$, and CrSBr, FM correlations within individual layers coexist with weaker AFM interlayer coupling, resulting in A-type AFM order  \cite{Peng2020CrPS4,McGuire2017CrCl3,Gisser1990CrSBr,lopez2022dynamic}. In contrast, other Cr-based van der Waals magnets exhibit FM interlayer alignment, demonstrating that the sign of the interlayer exchange is highly sensitive to the material-specific bonding geometry, ligand-mediated hybridization, and stacking configuration \cite{Siberchicot1996CrSiTe3,Jin2025CrXTe3}.
This sensitivity is particularly relevant to the closely related compounds CrSiTe$_3$ and CrGeTe$_3$. Although both contain Cr$^{3+}$ ions coordinated by Te, differences in their crystal structure and electronic correlations modify the Cr-Te hybridization and the balance among competing exchange interactions. CrSiTe$_3$ exhibits a lower Curie temperature
($T_\text{C} \approx 33$~K) than CrGeTe$_3$ ($T_\text{C} \approx 60$-$70$~K),
illustrating the pronounced sensitivity of their magnetic interactions to these microscopic details \cite{Siberchicot1996CrSiTe3,Jin2025CrXTe3}.

CrSiTe\(_3\) provides a particularly interesting realization of this problem. It crystallizes in a layered rhombohedral structure composed of ABC-stacked honeycomb Cr layers, in which Cr\(^{3+}\) (\(S=3/2\)) ions are octahedrally coordinated by Te. The near-\(90^\circ\) Cr–Te–Cr geometry favors strong ferromagnetic intralayer superexchange, whereas the much weaker interlayer interactions control the crossover from \textit{quasi}-2D spin correlations to 3D magnetic order. Bulk CrSiTe\(_3\) orders ferromagnetically below \(T_\text{C}\approx33\) K, but substantial short-range magnetic correlations persist far above \(T_\text{C}\) \cite{casto2015strong,ron2019dimensional, zhang2019unveiling}. CrSiTe$_3$ also exhibits a pronounced coupling between its magnetic and lattice degrees of freedom \cite{gohil2025magnetic,casto2015strong,milosavljevic2018evidence}. Temperature-dependent structural measurements revealed anomalous negative thermal expansion below approximately 105~K, with both the in-plane $a$ and out-of-plane $c$ lattice parameters increasing upon cooling, while preserving the crystallographic symmetry~\cite{casto2015strong}. More sensitive nonlinear-optical measurements subsequently identified two subtle, symmetry-preserving lattice distortions near $T_{\mathrm{2D}} \sim 110$~K and $T_{\mathrm{3D}} \sim 60$~K, whose temperature dependences track the development of intralayer and interlayer spin correlations, respectively~\cite{ron2019dimensional}. These observations demonstrate that the lattice responds already to short-range magnetic correlations well above $T_{\mathrm{C}}$, highlighting the strong magnetoelastic character of CrSiTe$_3$.
At the microscopic level, the magnetic interactions in CrSiTe$_3$ are also highly sensitive to electronic correlations and orbital hybridization. ARPES combined with DFT+\(U\) calculations showed that the FM state is stabilized by superexchange involving occupied \(t_{2g}\)-derived and unoccupied \(e_g\)-derived states, while competing AFM exchange channels remain non-negligible. Importantly, the calculated interlayer exchange interactions evolve toward AFM coupling with increasing electronic correlation strength, placing CrSiTe$_3$ close to the boundary between the FM and A-type AFM states \cite{Sivadas2015CrXTe3}.

However, direct experimental evidence for this interlayer AFM channel is still lacking.
Consistently, neutron scattering \cite{williams2015magnetic}, nonlinear optical \cite{ron2019dimensional}, and ultrafast pump-probe studies \cite{nm2025revealing} establish CrSiTe$_3$ as a \textit{quasi}-2D ferromagnet, where strong intralayer exchange coexists with weak but finite interlayer coupling, however, without determining its nature. 
This interplay produces pronounced two-dimensional short-range correlations above $T_C$, while three-dimensional long-range ferromagnetic order is established below $T_\text{C} \approx 33~\mathrm{K}$. Interlayer correlations can become increasingly relevant already above $T_\text{C}$ as the system approaches the ordered state. Complementary XAS/XMCD measurements confirm strong $3d$-$5p$ covalent hybridization between Cr and Te that drives superexchange-mediated ferromagnetism \cite{achinuq2022covalent}, while inelastic neutron scattering studies further reveals topological magnon excitations with spin-orbit induced gaps at Dirac points, establishing CrSiTe$_3$ as a platform for tunable topological spin dynamics \cite{zhu2021topological}. Although signatures of a magnetic dimensional crossover in CrSiTe$_3$ underscore the importance of interlayer exchange, its magnitude and sign remain unresolved, as existing probes do not directly access them and leaving the role of interlayer exchange interaction a subject of experimental interest.

To directly access the relevant magnetic interactions, electron spin resonance (ESR) spectroscopy is advantageous as it probes collective spin dynamics rather than static or averaged responses, where the underlying spin interactions governing the long-wavelength modes ($q\!\approx\!0$) are explicitly entered into the resonance spectrum.
Operating in the GHz to sub-THz range with tunable magnetic fields (mT to several T), ESR is effective for resolving weak exchange interactions \cite{macneill2019gigahertz,xu2025magnetostatic}, magnetic anisotropy gaps \cite{ponomaryov2020nature}, and collective magnon modes \cite{li2023ultrastrong,sun2025temperature}, which are often inaccessible to standard experimental probes such as magnetometry, neutron scattering or optical spectroscopy.
In antiferromagnetically coupled layered systems, weak interlayer exchange should manifest as a splitting between in-phase and out-of-phase resonance modes, as commonly observed in synthetic antiferromagnets \cite{khodadadi2017interlayer,zivieri2000acoustical}, providing direct access to both the magnitude and sign of the coupling and thereby enabling ESR to uncover the otherwise elusive interlayer AFM exchange in CrSiTe$_3$.

Here, temperature-dependent high-resolution ESR measurements in $\mathrm{CrSiTe}_3$ reveal a resonance mode persisting from the paramagnetic to ferromagnetic phases, while an additional mode emerges near $50~\mathrm{K}$, in the precursor regime above $T_\text{C}$ where interlayer correlations become increasingly relevant.
 Frequency–magnetic field analysis over 100-300 GHz shows a nearly constant separation between the two modes, with the FMR branch exhibiting a finite zero-field gap. By excluding alternative origins, we attribute the additional mode to interlayer antiferromagnetic exchange coupling, thereby directly quantifying the weak but finite interlayer interactions previously unresolved in $\mathrm{CrSiTe_3}$.

\section{Experimental methods}

Magnetic resonance measurements were performed using a home-built broadband ESR spectrometer. 
It operates in induction mode, and a cryogen-free system allows magnetic fields of up to 16~T 
and temperatures down 
to 2~K~ \cite{vsedivy2023mepros,solodovnyk2023implementation}. The use of non-resonant (microwave-cavity-free) 
sample holders enables gapless operation in the 90-1100~GHz frequency range. Phase-sensitive 
detection with magnetic field modulation results in the derivative line shape of the microwave 
absorption spectra, i.e., $\mathrm{d}\chi/\mathrm{d}B$. 

In temperature and frequency-dependent measurements, the crystal was glued onto the reflecting 
mirror of the sample holder with its $c$ axis parallel to the applied magnetic field.
DC magnetization measurements were performed using a Quantum Design SQUID magnetometer (MPMS3).

\section{Results and discussion:}

\begin{figure}[ht]
    \centerline{\includegraphics[scale=0.65, clip]{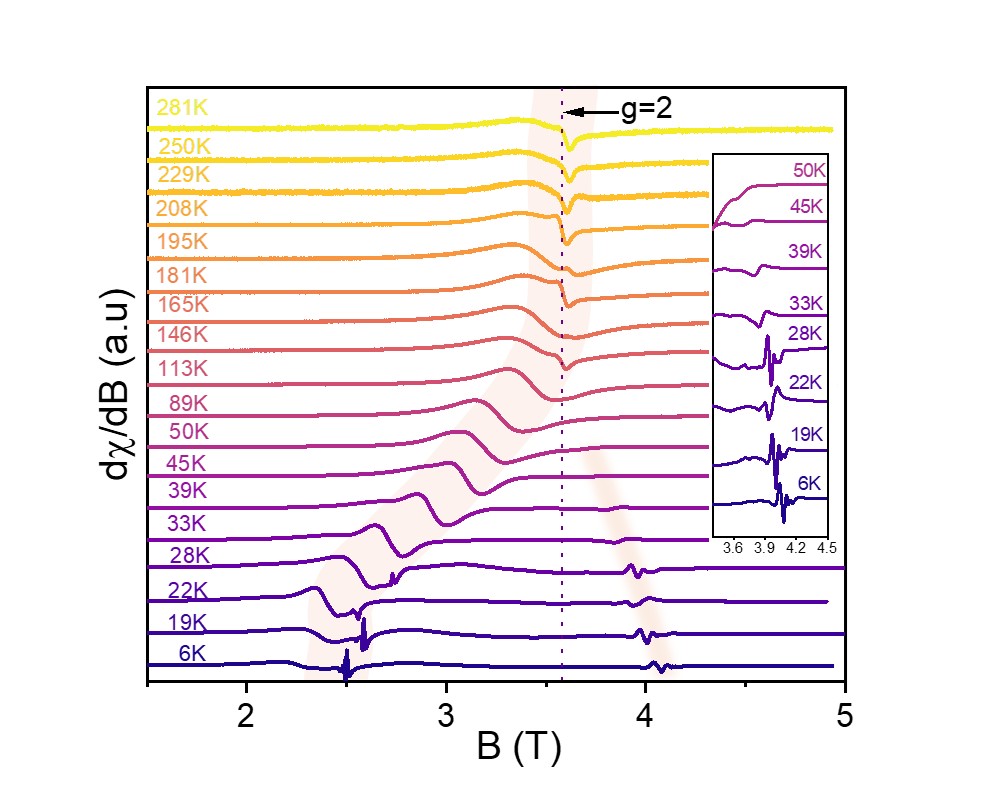}}
    \caption{Temperature-dependent ESR spectra of CrSiTe$_3$ at 100 GHz for $H\parallel{c}$. Vertical dashed line represents: free-electron resonance (g = 2). A resonance mode near g = 2 at 281 K temperature, shifting below g = 2 at low temperature; an additional mode appears at 50 K  above g = 2. Inset shows an enlarged view of the $g > 2$ region from 50 K.}
    \label{TESR}
\end{figure}

Fig.~\ref{TESR} presents the temperature-dependent ESR spectra of $\mathrm{CrSiTe_3}$ recorded from 281 K to 6 K at a microwave frequency of 100 GHz, with the magnetic field applied parallel to the crystallographic $c$-axis ($H \parallel c$). 
Applying the magnetic field along out-of-plane direction of the crystal provides the energetically favorable configuration for probing spin–spin correlations by ESR, because the system exhibits uniaxial magnetic anisotropy along that direction  \cite{Kittel1948FMR}. 
A spin-only reference line for free electron ($g = 2$) is drawn at the resonance field corresponding to a frequency of  100  $\mathrm{GHz}$, calculated using the Larmor equation, $\omega = \dfrac{g \mu_B H}{\hbar}$, where $\omega$ is the angular precession frequency, $g$ is the Land\'e $g$-factor, $\mu_B$ is the Bohr magneton, $H$ is the applied magnetic field, and $\hbar$ is the reduced Planck constant.
Upon cooling from $281$ K, well within the paramagnetic regime, the resonance mode ($H_{r1}$) initially lies close to the $g = 2$ reference line. This behavior is consistent with the local crystal-field environment produced by the Te octahedra surrounding the $\mathrm{Cr^{3+}}$ ions ($3d^3$, $S = 3/2$) in $\mathrm{CrSiTe_3}$, which effectively quenches the orbital angular momentum of the Cr $3d$ electrons and yields an approximately spin-only ground state \cite{clemente2023electron,zeisner2020electron}.
With further cooling, $H_{r1}$ shifts towards lower magnetic fields, reflecting the development of an internal magnetic field within the system associated with increasing ferromagnetic spin correlations \cite{zeisner2019magnetic}.  Meanwhile, a second resonance mode ($H_{r2}$) emerges at $50$ K above the $g = 2$ reference position and progressively shifts toward higher magnetic fields with decreasing temperature. In addition below 30 K, the resonance lines become distorted and develop additional spectral features due to electrodynamic effects in Faraday geometry under strong resonance conditions \cite{ivannikov2002high,mukhin1997magnetooptical}. The narrow spike-like features are likely associated with magnetostatic modes arising from finite-size and demagnetization effects ( \cite{SI} see Supplemental Material section SIII).

\begin{figure}[ht]
    \centerline{\includegraphics[scale=0.65, clip]{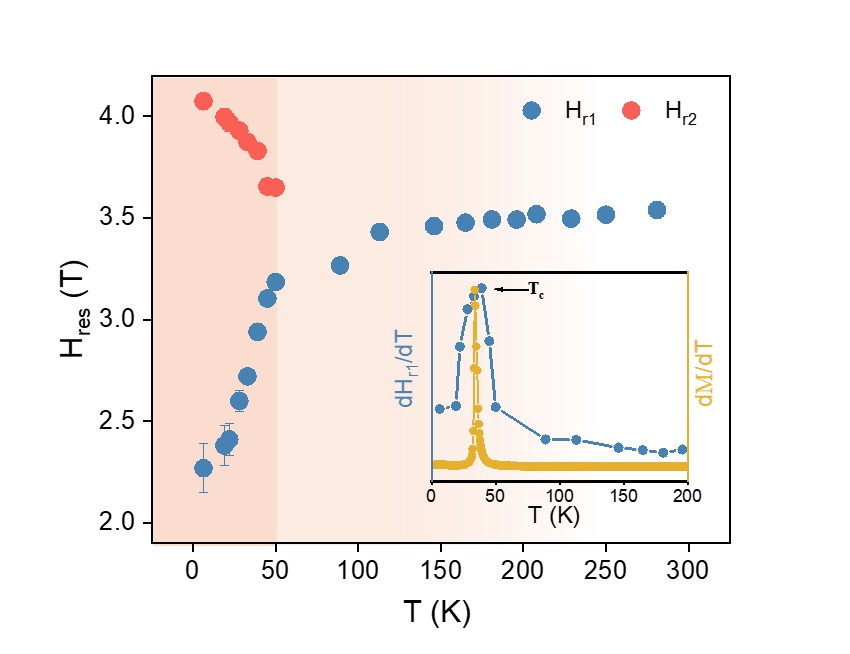}}
    \caption{Temperature dependence of the resonance modes $H_{r1}$ and $H_{r2}$. From left to right, the shaded background denotes the LRO, short-range FM-correlated, and paramagnetic regimes. Inset shows the temperature derivative of $H_{r1}$, $\frac{dH_{r1}}{dT}$, along with the temperature derivative of the magnetic moment, $\frac{dM}{dT}$.} 
    \label{RFT}
\end{figure}

The  resonance spectra were fitted using the first derivative of a Lorentzian line shape to 
determine the resonance fields. The extracted values were then used to obtain the temperature dependence of both resonance modes ($H_{r1}$, $H_{r2}$), as shown in Fig.~\ref{RFT}. $H_{r1}$ remains nearly independent of temperature down to about 200 K, consistent with paramagnetic behavior where spins undergo independent Zeeman precession. Below 200 K, $H_{r1}$ exhibits a distinct change in its slope, indicating the onset of short-range magnetic correlations  among the localized Cr$^{3+}$ spins \cite{casto2015strong}. 
 A pronounced change develops below approximately $50~\mathrm{K}$, indicating a crossover regime in which interlayer correlations and magnetic anisotropy become increasingly important \cite{ron2019dimensional, nm2025revealing}. The strongest change occurs near $33~\mathrm{K}$, consistent with the Curie temperature $T_\text{C}$ obtained from magnetometry data shown in the inset of Fig.~\ref{RFT} and with the establishment of three-dimensional long-range ferromagnetic order. The appearance of $H_{r2}$ near $50~\mathrm{K}$ therefore precedes $T_\text{C}$ and is more appropriately associated with the development of interlayer correlations in the dimensional-crossover regime rather than with the onset of long-range order itself.
Moreover, the opposite shift of $H_{r2}$ relative to $H_{r1}$ indicates that the interlayer exchange field competes with the magnetic anisotropy field.
To substantiate this interpretation, we exclude a spin-flop transition (SF) as a possible origin \cite{abraham2023magnetic,alfonsov2021magnetic}, since the corresponding magnetization ($M$-$H$) data show no discernible anomalies (see Supplemental Material section SIV).
Furthermore, shape demagnetization effects are unlikely to be the origin of the additional resonance mode $H_{r2}$, as its field separation from $H_{r1}$ is much larger than the demagnetization field ($\sim0.25$ T), and $H_{r2}$ exhibits consistent behavior across samples with different thicknesses (not shown). \cite{david1970shape}. In addition, perpendicular standing spin-wave excitations \cite{kapoor2021observation}, which typically require submicron thicknesses, are unlikely in the 100-300~GHz range, thereby excluding them as the origin of the $H_{r2}$ mode.

 To analyze the evolution of two resonance fields in the ESR spectra, and to infer the possible nature of the interlayer exchange interaction, we model the magnetization dynamics of $\text{CrSiTe}_3$ in the macrospin approximation by considering two identical layers of $\text{CrSiTe}_3$ with magnetic moments $\mathbf{M}_1 \hat{z}$ and $\mathbf{M}_2 \hat{z}$ coupled by an interlayer exchange $J_{\perp}$. Under an oscillating magnetic field $\mathbf{h}_{\text{rf}}(t) \perp \hat{z}$, time-dependent transverse components of the magnetic moments, $m_x(t)$ and $m_y(t)$, are induced such that
\begin{equation}
\mathbf{M}_i
=
M_s \hat{z}
+
m_{ix}(t)\hat{x}
+
m_{iy}(t)\hat{y},
\quad
|m_{ix}|, |m_{iy}| \ll M_s 
\end{equation}
where $M_s$ is the saturation magnetization. The interlayer exchange energy of the system is given by $E = -\lambda \mathbf{M}_1 \cdot \mathbf{M}_2$, where $\lambda$ is the interlayer coupling constant and corresponding exchange field $H_{E1,2}=-\lambda M_{2,1}$ \cite{kittel1951theory}. The effective anisotropy field that accounts for both the magnetocrystalline  anisotropy($H_K$) and the demagnetization ($H_D$) effects is represented as $H_A$. Under a extertal magnetic field H, effective field acting on each layer $\mathbf H_{eff1,2}= H+H_{A1,2}-\lambda M_{2,1}$. Neglecting damping, the Landau-Lifshitz Gilbert (LLG) equations for the two-layer system are written as:
\begin{align}
\frac{d\vec{M}_1}{dt} &= -\gamma \, \vec{M}_1 \times \left( H_{eff1}\right)\hat{z} \label{eq:M1} \\
\frac{d\vec{M}_2}{dt} &= -\gamma \, \vec{M}_2 \times \left( H_{eff2}\right)\hat{z} \label{eq:M2}
\end{align}

For two identical ferromagnetic layers with $\mathbf{M}_1=\mathbf{M}_2$, the in-phase resonance condition $m_{1x}=m_{2x}$ and $m_{1y}=m_{2y}$ gives rise to a coherent collective precession mode described by
\begin{equation}
\omega = \gamma \left(H + H_A\right)
\label{eq:FMR}
\end{equation}
This relation reduces to the standard Kittel formula for ferromagnetic resonance (FMR) in the presence of a positive anisotropy field ($H_A>0$), and is assigned to the experimentally observed resonance mode $H_{r1}$.

Introducing an interlayer exchange coupling ($J_{\perp}$), an additional restoring torque acts between two ferromagnetic layers and modifies their coupled precessional dynamics. As a result, the transverse magnetization components acquire a relative phase difference, such that $m_{1x}=e^{i\phi}m_{2x}$ and $m_{1y}=e^{i\phi}m_{2y}$. For ferromagnetic interlayer coupling, the exchange energy is minimized at $\phi = 0$, corresponding to the in-phase mode in which both layers precess coherently. In this case, the system behaves as a single effective ferromagnet, and the resonance follows the conventional Kittel formula. Consequently, this mode does not give rise to a separate resonance, but coincides with the standard FMR mode ($H_{r1}$ for us).
In contrast, for antiferromagnetic (AFM) interlayer coupling, the total exchange energy is minimized at a relative phase of $\phi = \pi$. This configuration supports a collective excitation of an out-of-phase mode, wherein the spins of the constituent layers precess with a \(180^\circ\) phase difference. During this asymmetric precession, the dynamic deviation from the \(+z\) alignment induces a negative torque governed by the interlayer antiferromagnetic exchange interaction. Consequently, this negative torque reduces the effective internal field, which is manifested macroscopically as an upward shift in the resonance field by an amount determined by the interlayer exchange field (\(H_E\)) relative to the conventional uncoupled ferromagnetic resonance (FMR) mode \cite{rezende2020fundamentals}. The corresponding resonance condition is given by,
\begin{equation}
\omega = \gamma \left(H + H_A + 2{H}_{E} \right)
\label{eq:AMR}
\end{equation}
where $H_E$ is the effective interlayer exchange field and therefore describes the second resonance mode, $H_{r2}$ in our case.

\begin{figure}[ht]
    \centerline{\includegraphics[scale=0.65, clip]{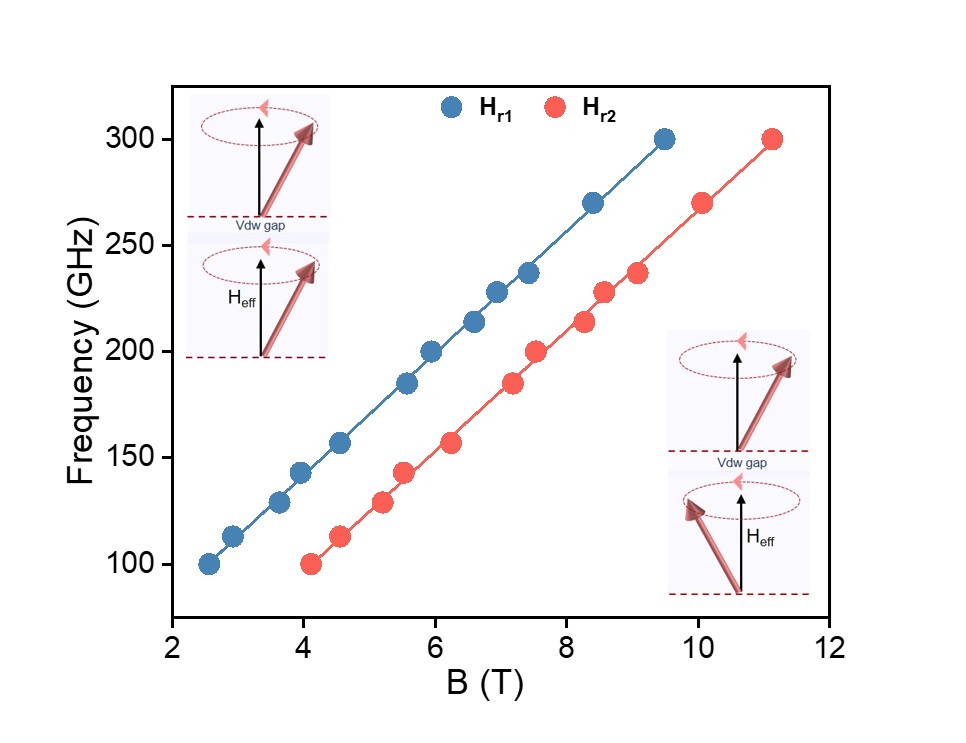}}
    \caption{Frequency dependence of the resonance modes $H_{r1}$ and $H_{r2}$ over the frequency range 100-300~GHz at $T = 19$~K. Both resonance modes are fitted using linear relations (see text). The underlying mechanism of the two resonance modes arises from the relative phase difference between spins in adjacent layers. Top left: $H_{r1}$, in-phase rotation between spins in two adjacent layers (zero phase difference); bottom right:$H_{r2}$, out-of-phase rotation between spins in two adjacent layers ($180^\circ$  phase difference).} 

        \label{FDR}
\end{figure}

The frequency–resonance field plot, obtained from HF-ESR measurements at 19 K (below $T_{\text{C}}$) over the frequency range of 100–300 GHz, is shown in Fig. S2. The frequency-dependent spectra reveal two distinct and consistent resonance modes. As depicted in Fig.~\ref{FDR}, both resonance fields, $H_{r1}$ and $H_{r2}$, shift linearly toward higher magnetic fields with increasing frequency, while the separation between the two modes ($\Delta H = 1.52$ T) remains nearly constant. This behavior suggests that the underlying spin correlations are largely unaffected by the applied magnetic field, thereby preserving their \textit{quasi}-2D character \cite{ponomaryov2020nature}.
  
The FMR mode $H_{r1}$ was fitted using  Eq.~(\ref{eq:FMR}) , yielding $\gamma/2\pi = 28.69~\text{GHz/T}$, consistent with other Cr-based systems. The zero-field intercept, $\gamma H_A = 27.15~\text{GHz}$, corresponds to an effective internal anisotropy field of $H_A = 0.94~\text{T}$.
Here, $H_A$ includes contributions from the intrinsic magnetocrystalline anisotropy ($H_K$) and the shape-induced demagnetization field ($H_D$).
For an infinite plane, the demagnetization field is given by $H_D = 4\pi M_s$ . In the present study, a $3 \times 3$ mm$^2$ single crystal with a thickness of approximately $200~\mu$m was used, whose large lateral dimensions relative to the thickness justify the infinite-plane approximation. Therefore,
from the 19 K $M$-$H$ data, the demagnetization field is estimated as $H_D \approx 0.25~\text{T}$, leaving a corresponding magnetocrystalline anisotropy field of $H_K \approx 1.19~\text{T}$.
The resonance mode $H_{r2}$ also exhibits a linear frequency dependence, Fig.~\ref{FDR}. Extrapolation of the fitted branch intercepts the magnetic-field axis at a finite positive value of $\sim$ 0.5 T, indicating that the system remains in an off-resonance state below this threshold field. Physically, this reflects the need to overcome the interlayer exchange field, such that a sufficient effective field satisfying $H + H_A > 2H_E$ is required to excite the out-of-phase precession of spins in adjacent layers.
Fitting the $H_{r2}$ mode using  Eq.~(\ref{eq:AMR})  yields a gyromagnetic ratio $\gamma/2\pi = 28.35~\text{GHz/T}$. The nearly identical $\gamma$ values obtained for $H_{r1}$, indicating that both resonance modes originate from the same spin system. 
Therefore, the two resonance modes do not arise from multiple magnetic centers \cite{lin2010electron}, but instead represent distinct collective excitation modes of the same magnetic lattice. 
From the fit, the exchange field is estimated to be $H_{\mathrm{E}}= -0.76~\text{T}$, corresponding to an exchange energy of $-0.09~\text{meV}$. The negative sign of the exchange field signifies an interlayer antiferromagnetic interaction between adjacent layers \cite{khodadadi2017interlayer}.

  The coexistence of competing FM and AFM interlayer exchange pathways provides a natural microscopic framework for reconciling the predominantly FM bulk ground state with the AFM exchange component inferred from the additional ESR mode. Thus, previous bulk measurements identify the material as a ferromagnet with spins predominantly aligned along the $\pm z$ direction \cite{liu2016critical,williams2015magnetic}, stabilized by magnetocrystalline anisotropy. The present study, however, directly reveals and quantifies that a non-negligible interlayer AFM component remains active and is likely responsible for the recently established crossover from two-dimensional short-range correlations to three-dimensional long-range magnetic order. Accordingly, $\mathrm{CrSiTe_3}$ can be viewed as a forced-ferromagnetic system in close proximity to an A-type antiferromagnetic or synthetic antiferromagnetic state \cite{chen2024electrical}.
  Interestingly, for a true A-type antiferromagnet or synthetic antiferromagnet, applying a magnetic field with $H < 2H_E$ continuously changes the relative angle between spins in adjacent layers before reaching the forced ferromagnetic state \cite{li2023ultrastrong,macneill2019gigahertz}. Consequently, the out-of-phase resonance mode becomes nonlinear in the frequency–field relation, and the separation between in-phase and out-of-phase modes varies with field. However, in $\mathrm{CrSiTe_3}$, no measurable field-dependent canting between adjacent-layer spins is observed \cite{casto2015strong}. As a result, the out-of-phase mode remains linear, and the mode separation stays nearly constant at $2H_E$ ($\sim 1.52 \mathrm{T}$). This behavior further supports that $\mathrm{CrSiTe_3}$ resides in a predominantly ferromagnetic state with a finite but subdominant interlayer antiferromagnetic exchange component.

\begin{figure}[ht]
    \centerline{\includegraphics[scale=0.65, clip]{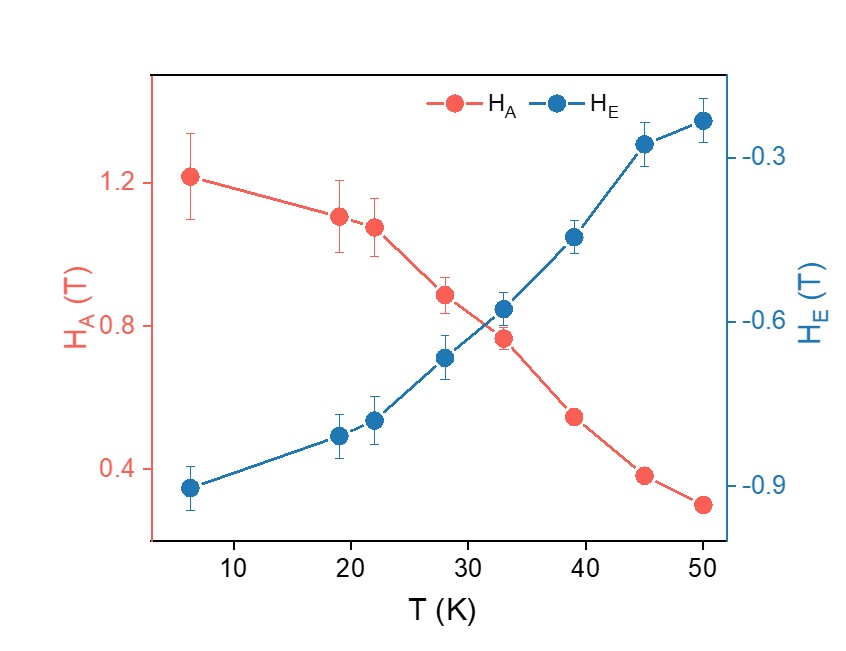}}
    \caption{Temperature dependence of the anisotropy field ($H_A$) and interlayer antiferromagnetic exchange field ($H_E$) from 50 K to 6 K. Both fields increase with decreasing temperature, indicating enhanced magnetic anisotropy and interlayer exchange coupling at low temperatures.}
    \label{TDE}
\end{figure}

Furthermore, the temperature-dependent anisotropy and exchange fields were extracted from the temperature evolution of the resonance fields($H_{r1}$,$H_{r2}$) as shown in Fig.~\ref{TDE}. A  finite anisotropy is observed even above the Curie temperature ($T_\text{C}$), indicating the presence of short-range magnetic correlations. 
With decreasing temperature, the anisotropy field gradually increases, as expected for a uniaxial anisotropic system where thermal fluctuations are progressively suppressed and the intrinsic magnetic anisotropy becomes more prominent.
Likewise, the antiferromagnetic interlayer exchange field also increases upon cooling. 
Consequently, the enhanced interlayer coupling may promote AFM correlations and simultaneously compete with the dominant in-plane ferromagnetic order.

To examine a possible microscopic basis for the competing interlayer response, we evaluated the intra- and interlayer exchange interactions for structures representing the experimentally observed thermal lattice evolution. The exchange parameters were obtained by mapping the total energies of ten collinear magnetic configurations onto a Heisenberg Hamiltonian (see Supplemental Material). For $U_{\mathrm{eff}}=3$ eV, the dominant nearest-neighbor intralayer interaction $J_{1}$ is strongly ferromagnetic and increases from 3.548 meV for the 105 K structure to 4.187 meV for the 28 K structure, consistent with robust FM correlations within the Cr layers (see Table S1 and Fig. S7 in Supplemental Material).
Our calculated intralayer exchange interactions are broadly consistent with those reported by Zhang et al. \cite{zhang2019unveiling}, particularly the dominant FM nearest-neighbor coupling.  In contrast, the substantially weaker interlayer exchange network is intrinsically competing. In particular,  $J_{z1}$ and $J_{z3}$ are AFM, whereas $J_{z2}$ is FM. At 105 K, $J_{z1}=-0.596$ meV, $J_{z2}=+0.169$ meV, and $J_{z3}=-0.183$ meV. Upon cooling to the structure corresponding to 28 K, $J_{z1}$ and $J_{z3}$ evolve to $-0.638$ and $-0.291$ meV, respectively, whereas the competing FM $J_{z2}$ decreases to $+0.136$ meV. Thus, the experimentally observed lattice evolution \cite{casto2015strong} does not simply enhance an overall interlayer exchange scale, rather, it redistributes the balance among several competing interlayer pathways toward stronger AFM contributions. In particular, the magnitude of $J_{z3}$ increases by approximately 59\%, while $J_{z1}$ increases by approximately 7\% and the competing FM $J_{z2}$ is reduced by approximately 20\%. The same qualitative evolution is obtained for the second Hubbard-parameter set and for SOC-relaxed structures (see Tables S4,  S5, and Fig. S8 in Supplemental Material), demonstrating the robustness of this trend. The temperature labels used in these calculations refer to the experimental lattice parameters and the associated thermally induced strain \cite{casto2015strong}.

These results provide a microscopic framework for interpreting the ESR measurements. The negative effective interlayer exchange field extracted from ESR is consistent with the presence of substantial AFM components in the microscopic interlayer exchange network obtained from DFT+$U$. Importantly, both experiment and calculations indicate an increasing importance of AFM interlayer interactions upon cooling. Namely, the magnitude of the effective AFM exchange field obtained from ESR increases at lower temperature, while the DFT+$U$ calculations show a strengthening of the AFM $J_{z1}$ and $J_{z3}$ interactions accompanied by a reduction of the competing FM $J_{z2}$ contribution. This common temperature evolution supports the interpretation of the additional ESR branch as an out-of-phase collective response associated with competing AFM interlayer exchange. We emphasize, however, that the effective exchange field extracted from ESR should not be directly identified with any individual microscopic $J_{zi}$, and that the static DFT+$U$ calculations establish the evolution of the underlying exchange network rather than the temperature at which the additional resonance becomes ESR-active; its visibility also depends on the development of interlayer correlations and on the dynamics and selection rules of the collective modes.
\section{conclusion}
In summary, electron spin resonance (ESR) is used to determine and quantify the interlayer magnetic exchange coupling of CrSiTe$_3$. The primary resonance mode $H_{r1}$ shows a signature of short-range magnetic  
correlations below $\sim 200\,\mathrm{K}$, marked by a change in slope. A more pronounced slope change occurs at $\sim 50,\mathrm{K}$, reflecting 
 a crossover toward a regime in which interlayer correlations become increasingly important. 
At this crossover emergence of an additional resonance mode $H_{r2}$, corresponds to an interlayer exchange-driven resonance mode.  
An antiferromagnetic component of the interlayer exchange produces a distinct out-of-phase mode, satisfying the energy minimization condition. Frequency dependence at 19 K reveals linear behavior of two distinct modes with constant field separation, suggesting no change in the relative angle between spins in adjacent layers with magnetic field. By fitting two distinct modes, the anisotropy field is estimated to be $0.94\,\mathrm{T}$ and the interlayer exchange field to be $-0.76\,\mathrm{T}$. The negative sign of the effective interlayer exchange field indicates 
a substantial antiferromagnetic component of the interlayer coupling  in CrSiTe$_3$.  Despite the antiferromagnetic interlayer exchange, other competing interlayer ferromagnetic couplings establish a bulk ferromagnetic ground state instead of an A-type antiferromagnetic order. 
Furthermore, the temperature dependence of the effective exchange field shows an increase upon lowering the temperature, indicating an increasing importance of the AFM interlayer contribution. Consistent with this picture, DFT+U calculations reveal a strongly FM intralayer exchange network coexisting with substantially weaker and competing FM and AFM interlayer interactions. The experimentally observed thermal lattice evolution redistributes the balance among these competing interlayer exchange pathways toward stronger AFM contributions upon cooling. Therefore, the present study highlights the potential of ESR for investigating interlayer magnetic coupling and collective spin dynamics in van der Waals magnetic systems, including artificial heterostructures.

\section{Acknowledgments}
SM would like to acknowledge Mr.Samyabrata Paria,  Dr.Bikash Das and Dr.Manik Kuila for their technical assistance. SD gratefully acknowledges insightful discussions with Prof. Abhishek Dey. SM, SDas acknowledge UGC for the fellowship. SD acknowledges the financial support from ANRF grant No.ANRF/ARG/2025/004931/PS.
SD also acknowledges support from the Institute Travel grant and the Technical Research Centre (TRC), IACS, Kolkata.
Z.S. was supported by ERC-CZ program (project LL2101) from Ministry of Education Youth and Sports (MEYS). M.B. and U.J. acknowledge financial support from the National Science Centre (NCN), Poland under
the grant no. 2024/53/B/ST3/04258. M.B. and U.J. gratefully acknowledge Polish high-performance computing infrastructure PLGrid (HPC Center: ACK Cyfronet AGH) for providing computer facilities and support within computational grant no. PLG/2025/018673. 

\section{References}

\bibliography{references}

\end{document}